\documentclass[conference]{IEEEtran}
\usepackage[latin9]{inputenc}
\usepackage{verbatim}
\usepackage{algorithm2e}
\usepackage{tikz}
\usepackage{amsmath}
\usepackage{amssymb}
\usepackage{graphicx}

\makeatletter

\providecolor{lyxadded}{rgb}{0,0,1}
\providecolor{lyxdeleted}{rgb}{1,0,0}
\usetikzlibrary{calc}
\newcommand{\lyxobjectsout}[1]{%
  \bgroup%
  \color{lyxdeleted}%
  \tikz{
    \node[inner sep=0pt,outer sep=0pt](lyxdelobj){#1};
    \draw($(lyxdelobj.south west)+(2em,.5em)$)--($(lyxdelobj.north east)-(2em,.5em)$);
  }
  \egroup%
}

\DeclareRobustCommand{\lyxdisplayobjdeleted}[4][]{%
  \ifx#4\empty\else%
     \leavevmode\\%
     \lyxobjectsout{\parbox{\linewidth}{#4}}%
  \fi%
}
\DeclareRobustCommand{\lyxudisplayobjdeleted}[4][]{%
  \ifx#4\empty\else%
     \leavevmode\\%
     \raisebox{-\belowdisplayshortskip}{%
                \lyxobjectsout{\parbox[b]{\linewidth}{#4}}}%
     \leavevmode\\%
  \fi%
}

\IEEEoverridecommandlockouts
\usepackage{cite}
\usepackage{amsfonts}
\usepackage{textcomp}
\usepackage{xcolor}
\usepackage{multicol}

\DeclareMathOperator{\Tr}{Tr}
\DeclareMathOperator{\st}{subject~to}

\DeclareMathOperator*{\mini}{minimize}

\newcommand{\herm}{^{{\dagger}}}
\newcommand{\trans}{^{{\mathsf{T}}}}
\graphicspath{ {./figures/} }
\def\BibTeX{{\rm B\kern-.05em{\sc i\kern-.025em b}\kern-.08em
    T\kern-.1667em\lower.7ex\hbox{E}\kern-.125emX}}
\RestyleAlgo{ruled}
\usepackage[bookmarks=false,hidelinks]{hyperref}

\makeatother

\begin{document}
\title{A Novel Low-Complexity ISAC Beamforming for Multiuser Massive MIMO}
\author{\IEEEauthorblockN{Pavan Kumar Gadamsetty and Le-Nam Tran} \IEEEauthorblockA{School of Electrical and Electronic Engineering, University College
Dublin, Ireland\\
 Email: pavan.gvvr@ucd.ie; nam.tran@ucd.ie}}
\maketitle
\begin{abstract}
Integrated sensing and communication (ISAC) is a key enabler of 6G
networks, allowing radar sensing and multiuser communication to share
spectrum and hardware resources. In this paper, we investigate joint
transmit beamforming for a dual-function massive multiple-input and
multiple-output (MIMO) system that simultaneously serves radar targets
and communication users via a weighted superposition of radar waveforms
and communication symbols. Unlike conventional semidefinite programming
(SDP)-based approaches that rely on covariance matrix lifting, we
directly design the transmit beamforming matrix, thereby avoiding
the design of a high-dimensional covariance matrix. This eliminates
the need for semidefinite relaxation and significantly reduces computational
complexity. The resulting design problem, which incorporates radar
beampattern shaping, multiuser SINR constraints, and per-antenna power
limits, is highly non-convex. To address this challenge, we propose
a low-complexity successive convex approximation (SCA)-based second-order
cone programming (SOCP) scheme that jointly updates all beamforming
variables at each iteration using first-order convex surrogates. The
proposed framework further supports reduced-dimensional radar beamforming
for practical large-scale MIMO-ISAC implementation. Numerical results
demonstrate that the proposed method achieves near-benchmark beampattern
performance with substantially reduced computational complexity.
\end{abstract}


\section{Introduction}

The next-generation wireless communication systems are being developed
to address the rapidly increasing demands on network capacity, which
in turn creates a pressing need for more efficient spectrum utilization
\cite{Luis_2012_ISACIntro_IEEEJsac}. Due to spectrum scarcity, spectrum
sharing between wireless communication and radar systems has been
proposed as a promising solution, enabling both functionalities to
operate simultaneously over the same frequency bands \cite{Lajos_2024_ISACIntro_IEEE_WC}.
In this context, integrated sensing and communication (ISAC) is an
emerging paradigm for next-generation (6G) wireless systems, where
communication and radar sensing functionalities are jointly designed
within a unified architecture \cite{Yan_2022_ISACIntro_IEEE_IOT}.
By enabling both data transmission and sensing using the same hardware
and spectral resources, ISAC significantly improves spectrum efficiency
and reduces system cost \cite{Stefano_2022_ISACIntro_IEEE_JSAC}.
Moreover, this integration enables wireless networks not only to communicate
but also to perceive and interact with their surroundings, making
ISAC a key enabler for applications such as autonomous driving, smart
cities, and intelligent transportation systems \cite{Athina_2022_ISACIntro_IEEE_comm}.

For multiple-input and multiple-output (MIMO)-ISAC systems, transmit
beamforming is preferred over information embedding approaches \cite{Xiao_2021_ISAC_TBF_IEEE_Globecom}.
In this framework, multiple transmit antennas are exploited to generate
multiple beams directed toward communication users and radar targets
\cite{Lajos_2018_ISAC_TBF_IEEE_TWC}. In this way, transmit beamforming
allows separate waveforms for each function, and thus, can support
higher data rates while maintaining reliable radar performance. Consequently,
the main design objective is to jointly optimize the communication
and radar beamformers so that each function can operate effectively
without compromising the other.

Several beamforming design methods for MIMO-ISAC systems have been
reported in the recent literature. In \cite{Qian_2022_MIMOISAC_IEEE_Globecom},
transmit beamformers are designed using a majorization--minimization
(MM) algorithm, which lacks global optimality guarantees.%
{} In contrast, semidefinite programming (SDP)-based methods in \cite{Yonina_2020_ISAC_IEEE_TSP}
and \cite{Zhi_2023_robust_IEEE_TVT} provide convergence guarantees
and jointly optimize beamforming for radar beampattern shaping and
communication SINR constraints. However, the SDP-based methods incur
high computational complexity, limiting their practicality for large-scale
antenna arrays. Low-complexity approaches, such as the subspace-based
method in \cite{Ye_2025_lowcomplexity_IEEERad} and the block-coordinate-descent
(BCD)-based algorithm in \cite{Hongbin_2024_lowcomplexity_IEEE_IOT},
reduce computational complexity but remain confined to low-dimensional
MIMO systems. In \cite{Peter_2023_lowcomplexity_IEEE_Globecom}, a
low-complexity linear programming based formulation is developed for
massive MIMO-ISAC systems. However, it optimizes only power allocation
over a fixed beamforming structure rather than directly designing
the beamformers. Overall, existing low-complexity approaches are largely
restricted to conventional MIMO systems or simplified formulations
and do not explicitly address practical requirements such as communication
quality of service (QoS) and sensing targets effectively.

{} In this paper, we aim to jointly design the radar and communication
beamforming matrices to achieve the desired transmit beampattern under
communication  QoS and transmit power constraints. Unlike the above-mentioned
designs and existing SDP-based ISAC beamforming methods that optimize
a high-dimensional transmit covariance matrix, we propose a low-complexity
successive convex approximation (SCA)-based framework that directly
optimizes the transmit beamforming matrix, thereby avoiding covariance
lifting, semidefinite relaxation, and rank-recovery procedures. Furthermore,
the proposed mean absolute error (MAE)-based formulation, together
with auxiliary and slack variables, enables an efficient second-order
cone programming (SOCP) implementation with convergence guarantees
and can be extended to a mean squared error (MSE)-based formulation.
The proposed framework also supports reduced-dimensional radar beamforming,
where only a small number of sensing beams are optimized instead of
the full radar covariance matrix, resulting in substantial complexity
reduction. The practical sensing performance metrics, such as target
detection probability and estimation accuracy, and their relationship
to the proposed beampattern-matching design criterion will be considered
in future work. Simulation results demonstrate that, in massive MIMO-ISAC
systems, near-benchmark beampattern performance and effective sidelobe
suppression can be achieved using only a few radar beams, thereby
validating the effectiveness of the proposed reduced-dimensional design.

\section{System Model and Problem Formulation \label{system_model}}

\begin{figure}[t]
\centerline{\includegraphics[width=0.65\columnwidth]{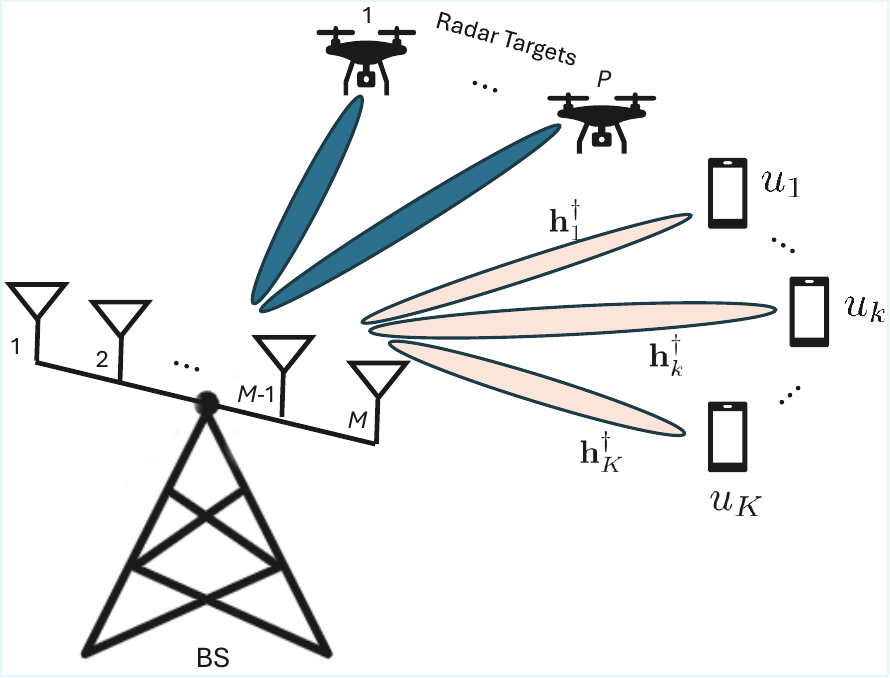}}
\caption{System model for massive MIMO-ISAC system.}

\label{ISAC_system}
\end{figure}

Consider a downlink massive MIMO-ISAC system, as shown in Fig. \ref{ISAC_system}.
The system consists of a multi-antenna dual-function base station
(BS) equipped with $M$ transmit antennas, serving $K$ single-antenna
communication users denoted by $u_{k}$, where $k\in\mathcal{K\triangleq}\{1,2,\ldots,K\}$
and $K<M$, along with $P$ radar targets\footnote{Scalars are denoted by italic letters, bold lower (upper) case letters
denote column vectors (matrices). By $\mathbf{X}\trans$, $\mathbf{X}\herm$,
$||\mathbf{X}||_{F}$, $\Tr(\mathbf{X})$, $\Re$, $\Im$, we respectively
denote the transpose, conjugate transpose, Frobenius norm, trace,
real and imaginary components of a matrix $\mathbf{X}$. $\mathcal{O}(.)$
denotes the Bachmann--Landau notation.}. The BS simultaneously performs communication and sensing by transmitting
a linear superposition of communication and radar signals. The transmit
signal vector at time index $n$ is given by
\[
\mathbf{x}(n)=\mathbf{W}_{c}\mathbf{c}(n)+\mathbf{W}_{r}\mathbf{t}(n),
\]
where $\mathbf{c}(n)=[c_{1}(n),\ldots,c_{K}(n)]\trans\in\mathbb{C}^{K\times1}$
denotes the communication symbol vector intended for the $K$ users,
and $\mathbf{W}_{c}=[\mathbf{\mathbf{w}}_{1}\herm,\mathbf{\mathbf{w}}_{2}\herm,\ldots,\mathbf{\mathbf{w}}_{K}\herm]\herm\in\mathbb{C}^{M\times K}$
represents the corresponding communication beamforming matrix. Similarly,
$\mathbf{t}(n)=[t_{1}(n),\ldots,t_{b}(n)]\trans\in\mathbb{C}^{b\times1}$
denotes the radar waveform vector corresponding to $b$ sensing waveforms
(beams), and $\mathbf{W}_{r}=[\mathbf{\mathbf{w}}_{K+1}\herm,\mathbf{\mathbf{w}}_{K+2}\herm,\ldots,\mathbf{\mathbf{w}}_{K+b}\herm]\herm\in\mathbb{C}^{M\times b}$
represents the radar beamforming matrix. Here, $b\leq M$ denotes
the number of radar beamforming vectors, which is introduced to reduce
the effective design dimension. The overall transmit beamforming (or
precoding) matrix is defined as $\mathbf{W}=[\mathbf{W}_{c}\;\mathbf{W}_{r}]\in\mathbb{C}^{M\times(K+b)},$
which jointly processes both communication symbols and radar waveforms.

\noindent The transmit power or equivalently the beampattern, in
the angular direction $\theta$ is given by
\[
P(\theta;\mathbf{W})=\mathbf{a}(\theta)\herm\mathbf{W}\mathbf{W}\herm\mathbf{a}(\theta)=\bigl\Vert\mathbf{W}\herm\mathbf{a}(\theta)\bigr\Vert^{2}_{2},
\]
where $\mathbf{a}(\theta)$ is the array steering vector of direction
$\theta$.

To evaluate the radar performance, we adopt a loss function that consists
of a weighted combination of two components: the beampattern error
and the cross-correlation term. Specifically, the first component
measures the MAE between the desired reference beampattern and the
achieved beampattern, which is defined as follows:
\[
E_{1}(\mathbf{W},\alpha)=\frac{1}{L}\sum^{L}_{l=1}\Bigl|\alpha d(\theta_{l})-\bigl\Vert\mathbf{W}\herm\mathbf{a}(\theta_{l})\bigr\Vert^{2}_{2}\Bigl|,
\]
where $\alpha$ is a scaling factor, $d(\theta_{l})\in\{0,1\}$ denotes
the desired beampattern, and $\theta_{l},$ $l\in\mathcal{L}\triangleq1,\ldots,L$,
represents the set of sampled angle grid points. Unlike the MSE metric
that has been widely used in existing works such as \cite{Yonina_2020_ISAC_IEEE_TSP}
and \cite{Xiao_2021_ISAC_TBF_IEEE_Globecom}, which over-penalizes
large deviations, MAE provides balanced error weighting, resulting
in improved sidelobe suppression while preserving the desired mainlobe.
This is crucial in ISAC systems, where sidelobe peaks directly affect
interference and sensing accuracy.

The second component corresponds to the mean absolute cross-correlation
between different target directions, which is defined as follows:
\[
E_{2}(\mathbf{W})=\frac{2}{P^{2}-P}\sum^{P-1}_{p=1}\sum^{P}_{q=p+1}\Bigl|\mathbf{a}(\theta_{q})\herm\mathbf{W}\mathbf{W}\herm\mathbf{a}(\theta_{p})\Bigl|,
\]
where $\theta_{p},\;p=1,\ldots,P$ denotes the set of target directions.
The normalization factor $\frac{2}{P^{2}-P}$ accounts for the total
number of distinct direction pairs, $i.e.,$ $\frac{P^{2}-P}{2}$
. Finally, the overall radar loss function is given by
\begin{equation}
E(\mathbf{W},\alpha)=E_{1}(\mathbf{W},\alpha)+w_{c}E_{2}(\mathbf{W}),
\end{equation}
where $w_{c}$ is a weighting factor that balances the two components%
. The received signal at the $k$-th user is given by
\[
r_{k}(n)=\mathbf{h}_{k}\herm\Bigl(\mathbf{w}_{k}c_{k}(n)+\sum^{K}_{j=1,j\neq k}\mathbf{w}_{j}c_{j}(n)+\mathbf{W}_{r}\mathbf{t}(n)\Bigr)+n_{k}(n),
\]
where $\mathbf{h}_{k}\herm$ denotes the channel vector of the $k$-th
user and $n_{k}$ represents additive white Gaussian noise with variance
$\sigma^{2}$.

To evaluate the communication performance, we adopt the signal-to-interference-plus-noise
ratio (SINR) as the metric. Assuming mutually independent and uncorrelated
unit-power communication symbols and radar waveforms, the SINR at
the $k$-th user is given by 
\begin{equation}
\gamma_{k}=\frac{|\mathbf{h}_{k}\herm\mathbf{w}_{k}|^{2}}{\sum_{j\neq k}|\mathbf{h}_{k}\herm\mathbf{\mathbf{w}}_{j}|^{2}+\bigl\Vert\mathbf{h}_{k}\herm\mathbf{W}_{r}\bigl\Vert^{2}_{2}+\sigma^{2}}.
\end{equation}
To ensure user fairness, each user is guaranteed a minimum level of
communication QoS, expressed as $\gamma_{k}\geq\Gamma$,$\;\forall k\in\mathcal{K}$,
where $\Gamma$ is a predefined SINR threshold. The per-antenna power
constraint implies that, for each transmit antenna $m\in\mathcal{M}\triangleq1,\ldots,M$,
the transmit power satisfies $[\mathbf{W}\mathbf{W}\herm]_{m,m}=P_{t}/M$,
where $P_{t}$ denotes the total transmit power at the BS. The equal
per-antenna power allocation ensures that all antenna elements contribute
uniformly to target sensing, preventing excessive power concentration
on a subset of antennas. This leads to a more robust and practically
realizable transmit beampattern.

Therefore, the problem of jointly designing the precoding matrix $\mathbf{W}$
and scaling parameter $\alpha$ to optimize the radar transmit beampattern
under communication QoS and transmit power constraints  is formulated
as follows: 
\begin{subequations}
\label{eq:orgin_prob}
\begin{align}
\mini_{\mathbf{W},\alpha} & \quad E(\mathbf{W},\alpha),\label{eq:Objective1}\\
\st & \quad\gamma_{k}\geq\Gamma,\quad\forall k\in\mathcal{K},\label{eq:SINR_const}\\
 & \quad[\mathbf{W}\mathbf{W}\herm]_{m,m}=P_{t}/M,\quad\forall m\in\mathcal{M},\label{eq:Power_const}
\end{align}
\end{subequations}
where \eqref{eq:SINR_const} ensures that the QoS requirement of each
user is satisfied.   Constraint \eqref{eq:Power_const} enforces 
equal power allocation across all transmit antennas. It is important
to note that the objective function in \eqref{eq:Objective1} is quadratic
in $\mathbf{W}$, and both the SINR and the equal power constraints
are non-convex due to their quadratic dependence on $\mathbf{W}$.

\section{Proposed Method\label{proposed_method}}

In this section, we present the proposed SCA-based framework to solve
\eqref{eq:orgin_prob} by applying a series of convex approximations.

First, we note that the non-convex SINR constraint in \eqref{eq:SINR_const}
can be reformulated as the following convex constraints
\begin{subequations}
\label{eq:SINR:convex}
\begin{align}
\Im\{\mathbf{h}_{k}\herm\mathbf{w}_{k}\} & =0,\\
\Re\{\mathbf{h}_{k}\herm\mathbf{w}_{k}\} & \geq\sqrt{\Gamma_{k}}\bigl\Vert[\mathbf{h}_{k}\herm\mathbf{W}_{-k},\sigma]\bigl\Vert_{2},\quad\forall k\in\mathcal{K},
\end{align}
\end{subequations}
where $\mathbf{W}_{-k}=[\mathbf{w}_{1},\ldots,\mathbf{w}_{k-1},\mathbf{w}_{k+1},\ldots,\mathbf{\mathbf{w}}_{K+b}]$
represents all beamformers except $\mathbf{w}_{k}.$ The equivalence
between \eqref{eq:SINR_const} and \eqref{eq:SINR:convex} is due
to the fact that  any phase rotation of $\mathbf{w}_{k}$ yields the
same SINR and transmit power.

Next, to make the problem tractable, the power constraint in \eqref{eq:Power_const}
is relaxed to an inequality, but a penalty term $-\bigl\Vert\mathbf{W}\bigl\Vert^{2}_{F}$
is added to the objective function to enforce equality to occur at
the optimality, which leads to the following problem.
\begin{subequations}
\label{eq:main_reg_prob1}
\begin{align}
\mini_{\mathbf{W},\alpha} & \ E(\mathbf{W},\alpha)-\mu\bigl\Vert\mathbf{W}\bigl\Vert^{2}_{F},\label{eq:reg_obj}\\
\st & \ \bigl\Vert\mathbf{W}\herm\mathbf{e}_{m}\bigl\Vert_{2}\leq\sqrt{\frac{P_{t}}{M}}\quad\forall m\in\mathcal{M},\label{eq:Power_const:relaxed}\\
 & \ \eqref{eq:SINR:convex},
\end{align}
\end{subequations}
where $\mu>0$ is the penalty parameter and $\mathbf{e}_{m}$ denotes
the $m$-th canonical basis vector, which extracts the transmit signal
corresponding to the $m$-th antenna. Since
\[
\ |\alpha d(\theta_{l})-\bigl\Vert\mathbf{W}\herm\mathbf{a}(\theta_{l})\bigl\Vert^{2}_{2}|=\begin{cases}
\bigl\Vert\mathbf{W}\herm\mathbf{a}(\theta_{l})\bigl\Vert^{2}_{2}, & d(\theta_{l})=0\\
\Bigl|\alpha-\bigl\Vert\mathbf{W}\herm\mathbf{a}(\theta_{l})\bigl\Vert^{2}_{2}\Bigl|, & d(\theta_{l})=1,
\end{cases}
\]
$E_{1}(\mathbf{W},\alpha)$ can be rewritten as
\begin{multline}
E_{1}(\mathbf{W},\alpha)=\frac{1}{L}\Biggl(\sum_{l\in\mathcal{L}_{0}}\bigl\Vert\mathbf{W}\herm\mathbf{a}(\theta_{l})\bigl\Vert^{2}_{2}\\
+\sum_{l\in\mathcal{L}_{1}}\Bigl|\alpha-||\mathbf{W}\herm\mathbf{a}(\theta_{l})\bigl\Vert^{2}_{2}\Bigl|\Biggr)\label{eq:L1_equi}
\end{multline}
where $\mathcal{L}_{0}=\{l|d(\theta_{l})=0\}$ denotes the set of
angles that are not of interest, and $\mathcal{L}_{1}=\{l|d(\theta_{l})=1\}$
represents the set of angles at which the transmit power is aimed.
The term $E_{1}(\mathbf{W},\alpha)$ is reformulated to obtain a more
tractable formulation. Accordingly, \eqref{eq:main_reg_prob1} can
be written as
\begin{subequations}
\label{eq:reg_prob2}
\begin{align}
\mini_{\mathbf{W},\alpha,\mathbf{y},\mathbf{\boldsymbol{\varepsilon}}} & \ \frac{1}{L}\sum_{l\in\mathcal{L}_{0}}\bigl\Vert\mathbf{W}\herm\mathbf{a}(\theta_{l})\bigl\Vert^{2}_{2}+\frac{1}{L}\sum_{l\in\mathcal{L}_{1}}|\alpha-y_{l}|+\kappa\sum_{l\in\mathcal{L}_{1}}\varepsilon_{l}\nonumber \\
 & +w_{c}E_{2}(\mathbf{W})-\mu\bigl\Vert\mathbf{W}\bigl\Vert^{2}_{F},\\
\st & \ y_{l}\geq\bigl\Vert\mathbf{W}\herm\mathbf{a}(\theta_{l})\bigl\Vert^{2}_{2},\;\forall l\in\mathcal{L}_{1},\label{eq:E1approx_low}\\
 & \ y_{l}\leq\bigl\Vert\mathbf{W}\herm\mathbf{a}(\theta_{l})\bigl\Vert^{2}_{2}+\varepsilon_{l},\;\forall l\in\mathcal{L}_{1},\label{eq:E1approx_up}\\
 & \ \eqref{eq:SINR:convex},\eqref{eq:Power_const:relaxed},
\end{align}
\end{subequations}
where $\mathbf{y}\triangleq[y_{1},\ldots,y_{|\mathcal{L}_{1}|}]\trans$
and $\mathbf{\boldsymbol{\varepsilon}}\triangleq[\varepsilon_{1},\ldots,\varepsilon_{|\mathcal{L}_{1}|}]\trans.$
The auxiliary variables $y_{l}$ are introduced to decouple the non-convex
term $|\alpha-||\mathbf{W}\herm\mathbf{a}(\theta_{l})\bigl\Vert^{2}_{2}|$.
The constraints are relaxed using slack variables $\varepsilon_{l}$,
allowing a controlled relaxation of the equality constraint.%
{} The penalty term weighted by $\kappa$ is incorporated into the objective
to ensure the tightness of the approximation.

We now turn to the non-convex cross-correlation term $E_{2}(\mathbf{W})$
in the objective function. To obtain a tractable formulation, the
auxiliary variables $t_{pq}$ and $\bar{t}_{pq}$ are introduced and
\eqref{eq:reg_prob2} can be equivalently rewritten as 
\begin{subequations}
\label{eq:reg_prob3}
\begin{align}
\mini_{\mathbf{W},\alpha,\mathbf{y},\mathbf{t},\bar{\mathbf{t}},\mathbf{\boldsymbol{\varepsilon}}} & \ \frac{1}{L}\sum_{l\in\mathcal{L}_{0}}\bigl\Vert\mathbf{W}\herm\mathbf{a}(\theta_{l})\bigl\Vert^{2}_{2}+\frac{1}{L}\sum_{l\in\mathcal{L}_{1}}|\alpha-y_{l}|+\kappa\sum_{l\in\mathcal{L}_{1}}\varepsilon_{l}\nonumber \\
 & +w_{c}\frac{2}{P^{2}-P}\sum^{P-1}_{p=1}\sum^{P}_{q=p+1}\sqrt{t^{2}_{pq}+\bar{t}^{2}_{pq}}-\mu\bigl\Vert\mathbf{W}\bigl\Vert^{2}_{F},\nonumber \\
\st & \ t_{pq}\geq\Bigl|\Re(\mathbf{a}(\theta_{q})\herm\mathbf{W}\mathbf{W}\herm\mathbf{a}(\theta_{p}))\Bigl|,\label{eq:RealPositive_const1}\\
 & \ \bar{t}_{pq}\geq\Bigl|\Im(\mathbf{a}(\theta_{q})\herm\mathbf{W}\mathbf{W}\herm\mathbf{a}(\theta_{p}))\Bigl|,\label{eq:Imagnegative_const2}\\
 & \enspace\eqref{eq:E1approx_low},\eqref{eq:E1approx_up},\\
 & \ \eqref{eq:SINR:convex},\eqref{eq:Power_const:relaxed},
\end{align}
\end{subequations}
 where $\mathbf{t}\triangleq\{t_{pq}\}_{p<q}$, $\mathbf{\bar{t}}\triangleq\{\bar{t}_{pq}\}_{p<q}$.
It is straightforward to check that both \eqref{eq:RealPositive_const1}
and \eqref{eq:Imagnegative_const2} must occur with equality at the
optimum. Otherwise, $t_{pq}$ and $\bar{t}_{pq}$ can be reduced,
yielding a smaller objective value which contradicts   the fact that
an optimal solution is found. This establishes the equivalence between
\eqref{eq:reg_prob2} and \eqref{eq:reg_prob3}.

For simplicity, we denote $\mathbf{a}(\theta_{p})$ and $\mathbf{a}(\theta_{q})$
as $\mathbf{a}_{p}$ and $\mathbf{a}_{q}$ respectively%
. We note that \eqref{eq:RealPositive_const1} and \eqref{eq:Imagnegative_const2}
are nonconvex but are easier to be approximated by convex constraints
in the context of the SCA framework. Specifically, \eqref{eq:RealPositive_const1}
and \eqref{eq:Imagnegative_const2} are equivalent to 
\begin{subequations}
\label{eq:real_img_const}
\begin{align}
t_{pq} & \geq\Re(\mathbf{a}_{q}\herm\mathbf{W}\mathbf{W}\herm\mathbf{a}_{p}),\\
t_{pq} & \geq-\Re(\mathbf{a}_{q}\herm\mathbf{W}\mathbf{W}\herm\mathbf{a}_{p}),\\
\bar{t}_{pq} & \geq\Im(\mathbf{a}_{q}\herm\mathbf{W}\mathbf{W}\herm\mathbf{a}_{p}),\\
\bar{t}_{pq} & \geq-\Im(\mathbf{a}_{q}\herm\mathbf{W}\mathbf{W}\herm\mathbf{a}_{p}).
\end{align}
\end{subequations}
 To deal with the above constraints, we recall that, for two arbitrary
complex-valued vectors $\mathbf{e}$ and $\mathbf{f}$, the following
equalities hold \cite{Mark_2023_SCA_ISAC_IEEE_Globecom}
\begin{subequations}
\begin{align}
\Re\{\mathbf{e}\herm\mathbf{f}\} & =\frac{1}{4}\Bigl(\bigl\Vert\mathbf{e}+\mathbf{f}\bigl\Vert^{2}-\bigl\Vert\mathbf{e}-\mathbf{f}\bigl\Vert^{2}\Bigr),\label{eq:real_quad}\\
\Im\{\mathbf{e}\herm\mathbf{f}\} & =\frac{1}{4}\Bigl(\bigl\Vert\mathbf{e}-j\mathbf{f}\bigl\Vert^{2}-\bigl\Vert\mathbf{e}+j\mathbf{f}\bigl\Vert^{2}\Bigr).\label{eq:imag_quad}
\end{align}
\end{subequations}
By applying \eqref{eq:real_quad}, \eqref{eq:imag_quad}, the constraints
in \eqref{eq:real_img_const} can be equivalently expressed as
\begin{subequations}
\begin{align}
t_{pq} & \geq\frac{1}{4}\Bigl[\bigl\Vert\mathbf{W}\herm(\mathbf{a}_{p}+\mathbf{a}_{q})\bigl\Vert^{2}-\bigl\Vert\mathbf{W}\herm(\mathbf{a}_{q}-\mathbf{a}_{p})\bigl\Vert^{2}\Bigr],\label{eq:slack3_real}\\
t_{pq} & \geq\frac{1}{4}\Bigl[\bigl\Vert\mathbf{W}\herm(\mathbf{a}_{q}-\mathbf{a}_{p})\bigl\Vert^{2}-\bigl\Vert\mathbf{W}\herm(\mathbf{a}_{p}+\mathbf{a}_{q})\bigl\Vert^{2}\Bigr],\label{eq:slack3_real2}\\
\bar{t}_{pq} & \geq\frac{1}{4}\Bigl[\bigl\Vert\mathbf{W}\herm(\mathbf{a}_{q}-j\mathbf{a}_{p})\bigl\Vert^{2}-\bigl\Vert\mathbf{W}\herm(\mathbf{a}_{q}+j\mathbf{a}_{p})\bigl\Vert^{2}\Bigr],\label{eq:slack4_imag2}\\
\bar{t}_{pq} & \geq\frac{1}{4}\Bigl[\bigl\Vert\mathbf{W}\herm(\mathbf{a}_{q}+j\mathbf{a}_{p})\bigl\Vert^{2}-\bigl\Vert\mathbf{W}\herm(\mathbf{a}_{q}-j\mathbf{a}_{p})\bigl\Vert^{2}\Bigr].\label{eq:slack4_imag}
\end{align}
\end{subequations}
In the above constraints, the negative quadratic terms are troublesome.
In light of SCA principles, we approximate them using the first-order
approximation. Specifically, for any vector $\mathbf{b}$, the following
inequality holds:
\begin{align}
\bigl\Vert\mathbf{W}\herm\mathbf{b}\bigl\Vert^{2} & \geq g(\mathbf{W},\mathbf{b};\mathbf{W}^{(n)})\nonumber \\
 & =2\Re(\mathbf{b}\herm\mathbf{W}^{(n)}\mathbf{W}\herm\mathbf{b})-\bigl\Vert\mathbf{W}^{(n)\herm}\mathbf{b}\bigl\Vert^{2},\label{eq:main_quad}
\end{align}
where $\mathbf{W}^{(n)}$ denotes the value of $\mathbf{W}$ at iteration
$n$. Note that $g(\mathbf{W},\mathbf{b};\mathbf{W}^{(n)})$ is a
linear function with respect to $\mathbf{W}$. Next, using \eqref{eq:main_quad},
\eqref{eq:real_img_const} is approximated as\begin{IEEEeqnarray}{c}
\begin{IEEEeqnarraybox}[][c]{rCl}
t_{pq} & \geq &\frac{1}{4}\Bigl[\bigl\Vert\mathbf{W}\herm(\mathbf{a}_{p}+\mathbf{a}_{q})\bigr\Vert^{2}-g(\mathbf{W},(\mathbf{a}_{q}-\mathbf{a}_{p});\mathbf{W}^{(n)})\Bigr],\\
t_{pq} & \geq & \frac{1}{4}\Bigl[\bigl\Vert\mathbf{W}\herm(\mathbf{a}_{q}-\mathbf{a}_{p})\bigl\Vert^{2}-g(\mathbf{W},(\mathbf{a}_{p}+\mathbf{a}_{q});\mathbf{W}^{(n)})\Bigr],\\
\bar{t}_{pq} & \geq&\frac{1}{4}\Bigl[\bigl\Vert\mathbf{W}\herm(\mathbf{a}_{q}-j\mathbf{a}_{p})\bigl\Vert^{2}-g(\mathbf{W},(\mathbf{a}_{q}+j\mathbf{a}_{p});\mathbf{W}^{(n)})\Bigr],\\
\bar{t}_{pq} & \geq &\frac{1}{4}\Bigl[\bigl\Vert\mathbf{W}\herm(\mathbf{a}_{q}+j\mathbf{a}_{p})\bigl\Vert^{2}-g(\mathbf{W},(\mathbf{a}_{q}-j\mathbf{a}_{p});\mathbf{W}^{(n)})\Bigr].
\end{IEEEeqnarraybox}
\IEEEeqnarraynumspace
\label{eq:real_imag_approx}
\end{IEEEeqnarray}Using \eqref{eq:main_quad}, the non-convex constraint \eqref{eq:E1approx_up}
is approximated as 
\begin{align}
y_{l} & \leq g(\mathbf{W},\mathbf{a}(\theta_{l});\mathbf{W}^{(n)})+\varepsilon_{l},\;\forall l\in\mathcal{L}_{1},\label{eq:E1_lowb}
\end{align}
where $g(\mathbf{W},\mathbf{a}(\theta_{l});\mathbf{W}^{(n)})=2\Re(\mathbf{a}(\theta_{l})\herm\mathbf{W}^{(n)}\mathbf{W}\herm\mathbf{a}(\theta_{l}))-\bigl\Vert\mathbf{W}^{(n)\herm}\mathbf{a}(\theta_{l})\bigl\Vert^{2}.$
We have convexified all nonconvex constraints. The remaining challenge
is the penalty term $-\bigl\Vert\mathbf{W}\bigl\Vert^{2}_{F}$ in
the objective function of \eqref{eq:reg_prob3}, which is non-convex.
To address this, we approximate it using a first order approximation
around $\mathbf{W}^{(n)}$ at iteration $n$. By incorporating this
approximation along with the previously derived transformations, the
original non-convex problem \eqref{eq:orgin_prob} is approximated
by a convex problem at each iteration. Specifically, the resulting
convex optimization problem at iteration $n+1$ is given by  \begin{IEEEeqnarray}{c}
\begin{IEEEeqnarraybox}[][c]{rl}
\mini_{\mathbf{W},\alpha,\mathbf{y},\mathbf{t},\bar{\mathbf{t}},\mathbf{\boldsymbol{\varepsilon}}} & \ \frac{1}{L}\left(\sum_{l\in\mathcal{L}_{0}}\bigl\Vert\mathbf{W}\herm\mathbf{a}(\theta_{l})\bigl\Vert_{2}^{2}+\sum_{l\in\mathcal{L}_{1}}|\alpha-y_{l}|\right)\\
 & +w_{c}\frac{2}{P^{2}-P}\sum_{p=1}^{P-1}\sum_{q=p+1}^{P}\sqrt{t_{pq}^{2}+\bar{t}_{pq}^{2}}+\kappa\sum_{l\in\mathcal{L}_{1}}\varepsilon_{l} \\
 & -\mu\left(2\Re(\Tr(\mathbf{W}^{(n)\herm}\mathbf{W}))-\bigl\Vert\mathbf{W}^{(n)}\bigl\Vert_{F}^{2}\right), \\
\st & \;\eqref{eq:E1approx_low},\eqref{eq:E1_lowb}, \\
 & \;\eqref{eq:real_imag_approx}\quad\forall p<q, \\
 & \ \eqref{eq:SINR:convex},\eqref{eq:Power_const:relaxed}.
\label{eq:reg_finale}
\end{IEEEeqnarraybox}
\IEEEeqnarraynumspace\label{eq:reg_final}
\end{IEEEeqnarray}We remark that the above problem is a SOCP, which can be efficiently
solved using modern solvers such as MOSEK \cite{mosek_2025}. Moreover,
the SCA-based iterative procedure ensures convergence to a stationary
point of the original non-convex problem, as outlined in Algorithm
\ref{alg:SCA}. This formulation also enables reduced-dimensional
beamforming ($i.e.,b\ll M$), thereby significantly lowering computational
complexity.
\begin{algorithm}[t]
\DontPrintSemicolon
\SetAlgoLined
\SetKwRepeat{Do}{do}{while}
\SetKwInput{Initialize}{Initialize}
\SetKwInOut{Input}{Input}
\SetKwInOut{Output}{Output}

\caption{SCA-based Beamformer Update \label{alg:SCA}}

\KwIn{ $\mathbf{W}^{(0)}$, $\mu>0$, $\kappa>0$.}

Set $n\leftarrow0$.\;

\Repeat{Convergence}{

Construct convex approximations around $\mathbf{W}^{(n)}$;\

Solve the resultant SOCP in ~\eqref{eq:reg_finale} to obtain $\mathbf{W}^{*},\alpha^{*}$;\

Update $\mathbf{W}^{(n+1)}$ $\leftarrow\mathbf{W}^{*}$, $\alpha^{(n+1)}\leftarrow\alpha^{*}$;\

$n\gets n+1$;\

}	

\KwOut{ Final beamformer $\mathbf{W}^{*}$, $\alpha^{*}$.}
\end{algorithm}

\section{Computational Complexity\label{sec:Complexity}}

The main computational burden of the SDP-based method in \cite{Yonina_2020_ISAC_IEEE_TSP}
stems from solving a QCSDP obtained via semidefinite relaxation (SDR),
whose worst-case complexity scales as $\mathcal{O}(K^{6.5}M^{6.5}\text{log}(\frac{1}{\epsilon})),$
where $\epsilon$ denotes the solution accuracy.%

Following the complexity analysis in \cite[Sec. 6.6.2]{ben_2001_lectures_complexity},
 the dominant per-iteration complexity scales as $\mathcal{O}(\sqrt{c}n^{3})$,
where $n$ and $c$ denote the number of real-valued optimization
variables and conic constraints, respectively. 

For our  SOCP problem in~\eqref{eq:reg_finale}, the total number
of real-valued optimization variables is given by $2M(K+b)+2|\mathcal{L}_{1}|+P(P-1)$,
where $b\leq M$ denotes the reduced radar beamforming dimension.
Furthermore, the number of SOC constraints is $2|\mathcal{L}_{1}|+2P(P-1)+K+M$.
The parameter $|\mathcal{L}_{1}|$ controls the trade-off between
computational complexity and beampattern resolution. Since $|\mathcal{L}_{1}|$
is treated as a fixed design parameter, it is omitted from the dominant-order
complexity expression. Consequently, the dominant number of variables
$n$ scales as $\mathcal{O}(M(K+b)),$ while the number of constraints
$c$ scales as $\mathcal{O}(M).$ Substituting these into the complexity
expression yields a total complexity of $\mathcal{O}\bigl(I_{SCA}M^{3.5}(K+b)^{3}\text{log}(\frac{1}{\epsilon})\bigr)$,
where $I_{SCA}$ is the number of SCA iterations. Note that, by reducing
the radar beamforming dimension from $M$ to $b$ (with $b\leq M$),
the complexity scales with $b$ instead of $M$, resulting in significant
complexity reduction compared with SDP-based approaches, particularly
when $b\ll M$.

\section{Simulation Results \label{sec:Conclusion-and-Future}}

In this section, we evaluate the proposed SCA-based joint beamforming
method and compare it with the benchmark SDP-based  beamforming approach
\cite{Yonina_2020_ISAC_IEEE_TSP}. We consider both radar-only and
ISAC beampatterns, and compare the proposed MAE- and MSE-based designs
with the SDP-based method. The simulation setup considers a uniform
linear array with half-wavelength spacing, with $M=64$ and $M=128$
 antennas and total transmit power $P_{t}=1$. The desired radar beampattern
consists of two main beams at $\theta=\pm40^{\circ}$, with a width
of $10^{\circ}$, over an angular range of {[}$-90^{\circ}$, $90^{\circ}${]}
sampled at $0.1^{\circ}$ resolution. The weighting factor $w_{c}$
is set to $1$ to balance the radar and communication objectives.
The communication channels follow i.i.d. Rayleigh fading with noise
variance $\sigma^{2}=0.01$, and $K=2,4$ users are considered. The
values $\mu=10,\;\kappa=0.01$ were determined empirically and found
to provide stable convergence across all scenarios. All results are
obtained using $200$ SCA iterations. The optimization problems are
solved using the CVX toolbox in MATLAB.  
\begin{figure}[tbh]
\centerline{\includegraphics[width=0.98\columnwidth]{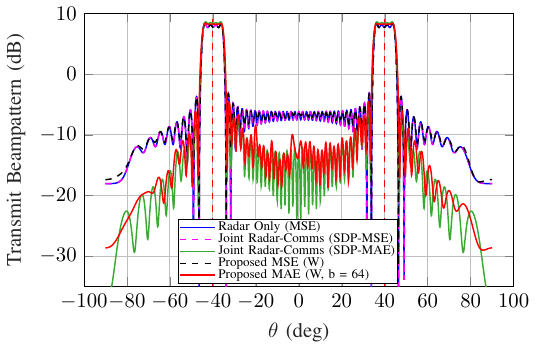}}
\caption{Transmit beampattern for $P=2$ at $\pm40{^\circ}$, $K=2$, $M=64$,
$P_{t}=1.0$, $\mu=10$, $\kappa=0.01$, $b=64$ for $200$ iterations.}
 \label{Comparison_all}
\end{figure}

\begin{figure}[tbh]
\centerline{\includegraphics[width=9cm,totalheight=5.5cm,keepaspectratio]{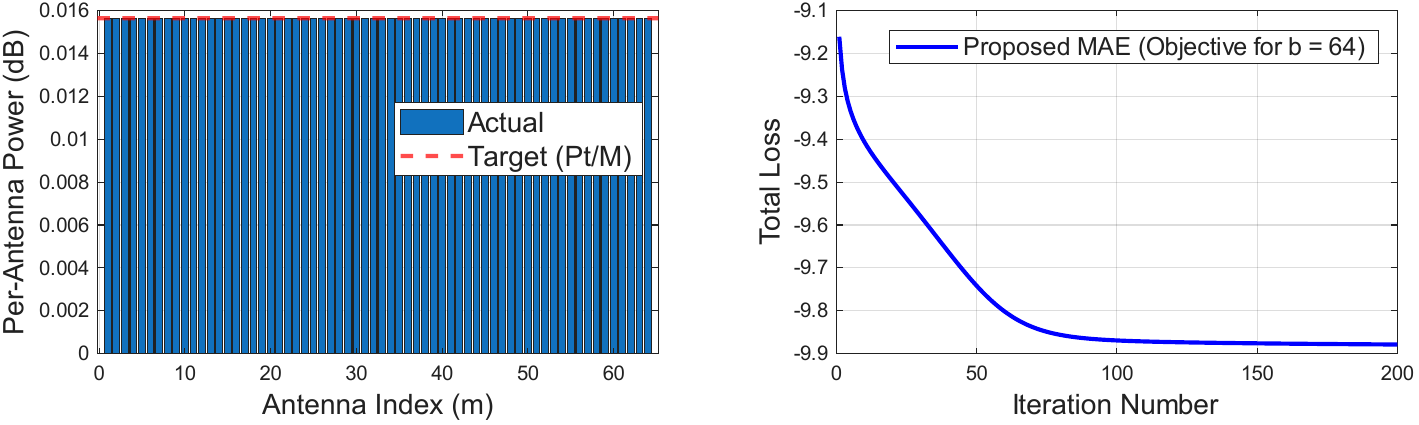}}
\caption{Power distribution and Convergence for $P=2$ at $\pm40{^\circ}$,
$K=2$, $M=64$, $P_{t}=1.0$, $\mu=10$, $\kappa=0.01$, $b=64$
for $200$ iterations.}

\label{Isac_convergence}
\end{figure}

We evaluate the MIMO radar beampatterns $P(\theta;\mathbf{R})$ for
the SDP-based approach and $P(\theta;\mathbf{W})$ for the SCA-based
method at $\Gamma=12$ dB for $K=2$, including the optimal radar-only
benchmark. As shown in Fig. \ref{Comparison_all}, the proposed method
achieves beampattern performance comparable to the SDP-based approach.
Notably, both the MAE- and MSE-based designs attain  sidelobe levels
similar to those achieved by SDR beamforming, demonstrating the effectiveness
of MAE as an alternative radar performance metric. Moreover, both
the MSE- and MAE-based formulations exhibit fast convergence within
a few iterations. In Fig. \ref{Isac_convergence}, we evaluate the
per-antenna power distribution and convergence for the proposed method.
As shown in the left-hand side of the figure, the per-antenna power
constraints are satisfied with equality, while on the right-hand side,
the objective function converges within approximately $80$ iterations.
However, 200 iterations are used in all simulations to ensure convergence
in all scenarios.

\begin{figure}[tbh]
\centerline{\includegraphics[width=0.98\columnwidth]{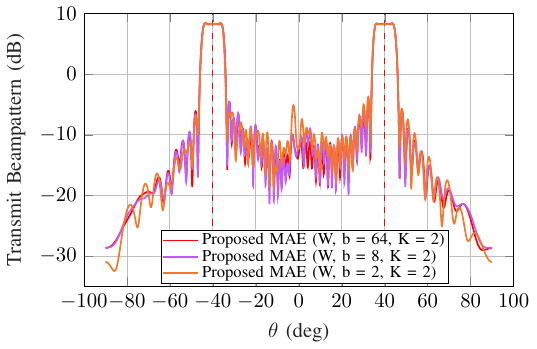}}
\caption{Transmit beampattern for $P=2$ at $\pm40{^\circ}$, $K=2$, $M=64$,
$P_{t}=1.0$, $\mu=10$, $\kappa=0.01,b=2,8$ and $64$ for $200$
iterations.}
 \label{Comparison_MAE_64M_2UE}
\end{figure}

\begin{figure}[tbh]
\centerline{\includegraphics[width=0.98\columnwidth]{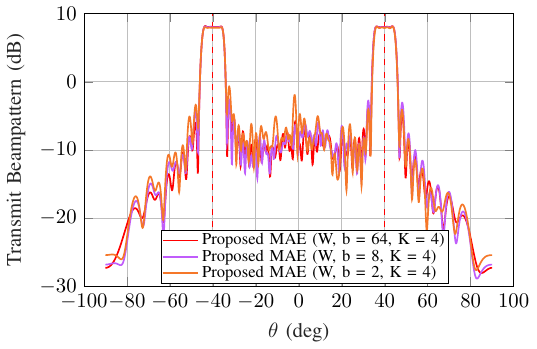}}
\caption{Transmit beampattern for $P=2$ at $\pm40{^\circ}$, $K=4$, $M=64$,
$P_{t}=1.0$, $\mu=10$, $\kappa=0.01$, $b=2,8$ and $64$ for $200$
iterations.}

\label{Comparison_MAE_64M_4UE}
\end{figure}

In Figs. \ref{Comparison_MAE_64M_2UE} and \ref{Comparison_MAE_64M_4UE},
we evaluate the radar transmit beampattern performance for different
numbers of communication users $K=2$ and $K=4,$ using a reduced
number of radar beamforming vectors instead of the full set of $M$
beamformers. Specifically, we consider $M=64$ and compare the performance
for $b=2$, $b=8,$ and $b=64$. The results show that even with only
$b=2$ and $8$, the proposed method achieves near-benchmark beampattern
performance by accurately detecting the targets, with only a slight
increase in sidelobe levels compared to using the full set of $M$
beamformers. This indicates that a low-dimensional beamforming structure
$(b\ll M)$ is sufficient to achieve near-benchmark beampattern performance
by capturing the dominant spatial features of the desired beampattern.

\begin{figure}[tbh]
\centerline{\includegraphics[width=0.98\columnwidth]{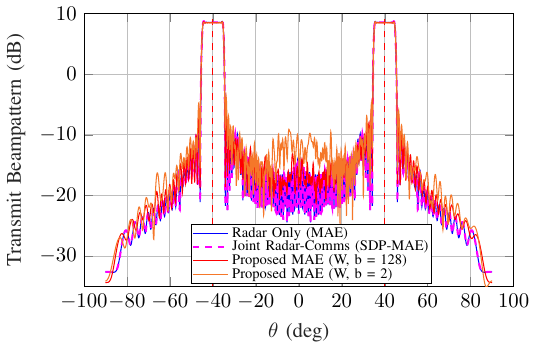}}\caption{Transmit beampattern for $P=2$ at $\pm40{^\circ}$, $K=2$, $M=128$,
$P_{t}=1.0$, $\mu=10$, $\kappa=0.01$ for $200$ iterations.}
 \label{Comparison_all-128}
\end{figure}

In Fig. \ref{Comparison_all-128}, we compare the MAE-based SDP and
proposed designs for $M=128,$ with $b=128$ and $b=2$. It can be
observed that the proposed method achieves beampattern performance
comparable to the SDP-based approach for this larger antenna configuration,
even with $b=2$. 

\begin{table}[t]
\caption{Computational complexity comparison}
\centering
\begin{tabular}{c c c c c}
\hline
$M$ & $b$ & $T_{\rm SDP}$ & $T_{\rm SCA}$ & $\eta$ (\%)  \\
\hline
64  & 2   & $4.98\times10^{13}$ & $1.07\times10^{10}$ & 99.98 \\
64  & 8   & $4.98\times10^{13}$ & $1.68\times10^{11}$ & 99.66 \\
64  & 64  & $4.98\times10^{13}$ & $4.82\times10^{13}$ & 3.21 \\
128 & 2   & $4.51\times10^{15}$ & $1.21\times10^{11}$ & 99.99 \\
128 & 8   & $4.51\times10^{15}$ & $1.52\times10^{12}$ & 99.96 \\
128 & 128 & $4.51\times10^{15}$ & $4.22\times10^{14}$ & 90.65 \\
\hline
\label{Tab:compu_comp}
\end{tabular}
\end{table}

\emph{Reduction in complexity:} To quantify the computational savings
achieved by the proposed framework, the percentage reduction in computational
complexity is defined as $\eta=\frac{T_{{\rm SDP}}-T_{{\rm SCA}}}{T_{{\rm SDP}}}\times100$,
where $T_{{\rm SDP}}$ and $T_{{\rm SCA}}$ denote the computational
complexities of the SDP-based and SCA-based methods, respectively.
The proposed algorithm converges within approximately 80 iterations,
$i.e.,$ $I_{SCA}=80$. Using the computational complexity expressions
derived in Section \ref{sec:Complexity}, the theoretical computational
complexities of both the SDP-based and SCA-based methods were evaluated
for $M=64$ and $M=128$ and the results are presented in Table~\ref{Tab:compu_comp}.

From Table~\ref{Tab:compu_comp}, it can be observed that the proposed
method achieves a significant reduction in computational complexity
compared with the SDP benchmark, particularly for smaller values of
$b$. Specifically, the complexity reduction exceeds $99\%$ for $b=2$
and $b=8$. However, when $b=M=64$, the dimensionality-reduction
benefit vanishes and the complexity approaches that of the benchmark
SDP formulation.

\section{Conclusion \label{sec:Conclusion-and-Future-1}}

We propose a novel SCA-based SOCP scheme for ISAC beamforming that
significantly reduces the computational complexity  compared to conventional
SDP-based methods. The proposed approach is well suited for practical
implementation at the BS, offering substantial computational savings.
Simulation results demonstrate that the proposed method achieves transmit
beampattern performance comparable to existing approaches while requiring
only a small number of radar beamforming vectors, thereby enabling
reduced-dimensional radar beamforming with effective sidelobe suppression
in massive MIMO-ISAC systems. Furthermore, the computational complexity
is reduced to $\mathcal{O}\bigl(I_{SCA}M^{3.5}(K+b)^{3}\text{log}(\frac{1}{\epsilon})\bigr)$,
which is significantly lower than that of SDP-based solutions. %

\bibliographystyle{IEEEtran}
\bibliography{mybib}

@article{Athina_2022_ISACIntro_IEEE_comm,
  title={Toward multi-functional 6{G} wireless networks: Integrating sensing, communication, and security},
  author={Wei, Zhongxiang and Liu, Fan and Masouros, Christos and Su, Nanchi and Petropulu, Athina P},
  journal={IEEE Commun. Mag.},
  volume={60},
  number={4},
  pages={65--71},
  year={2022},
  publisher={IEEE}
}

@article{Luis_2012_ISACIntro_IEEEJsac,
  title={Opportunistic sharing between rotating radar and cellular},
  author={Saruthirathanaworakun, Rathapon and Peha, Jon M and Correia, Luis M},
  journal={IEEE J. Sel. Areas Commun.},
  volume={30},
  number={10},
  pages={1900--1910},
  year={2012},
  publisher={IEEE}
}

@article{Lajos_2024_ISACIntro_IEEE_WC,
  title={Cooperative {ISAC} networks: Opportunities and challenges},
  author={Meng, Kaitao and Masouros, Christos and Petropulu, Athina P and Hanzo, Lajos},
  journal={IEEE Wireless Commun.},
  volume={32},
  number={3},
  pages={212--219},
  year={2024},
  publisher={IEEE}
}

@article{Yan_2022_ISACIntro_IEEE_IOT,
  title={Joint communication and sensing toward 6{G}: Models and potential of using {MIMO}},
  author={Fang, Xinran and Feng, Wei and Chen, Yunfei and Ge, Ning and Zhang, Yan},
  journal={IEEE Internet Things J.},
  volume={10},
  number={5},
  pages={4093--4116},
  year={2022},
  publisher={IEEE}
}

@article{Stefano_2022_ISACIntro_IEEE_JSAC,
  title={Integrated sensing and communications: Toward dual-functional wireless networks for 6{G} and beyond},
  author={Liu, Fan and Cui, Yuanhao and Masouros, Christos and Xu, Jie and Han, Tony Xiao and Eldar, Yonina C and Buzzi, Stefano},
  journal={IEEE J. Sel. Areas Commun.},
  volume={40},
  number={6},
  pages={1728--1767},
  year={2022},
  publisher={IEEE}
}

@article{Lajos_2018_ISAC_TBF_IEEE_TWC,
  title={{MU}-{MIMO} communications with {MIMO} radar: From co-existence to joint transmission},
  author={Liu, Fan and Masouros, Christos and Li, Ang and Sun, Huafei and Hanzo, Lajos},
  journal={IEEE Trans. Wireless Commun.},
  volume={17},
  number={4},
  pages={2755--2770},
  year={2018},
  publisher={IEEE}
}

@inproceedings{Mark_2023_SCA_ISAC_IEEE_Globecom,
  title={{SCA}-based beamforming optimization for {IRS}-enabled secure integrated sensing and communication},
  author={Kumar, Vaibhav and Chafii, Marwa and Swindlehurst, A Lee and Tran, Le-Nam and Flanagan, Mark F},
  booktitle={Proc. IEEE Global Commun. Conf.},
  pages={5992--5997},
  year={2023},
  organization={IEEE}
}

@article{Yonina_2020_ISAC_IEEE_TSP,
  title={Joint transmit beamforming for multiuser {MIMO} communications and {MIMO} radar},
  author={Liu, Xiang and Huang, Tianyao and Shlezinger, Nir and Liu, Yimin and Zhou, Jie and Eldar, Yonina C},
  journal={IEEE Trans. Signal Process.},
  volume={68},
  pages={3929--3944},
  year={2020},
  publisher={IEEE}
}

@inproceedings{Peter_2023_lowcomplexity_IEEE_Globecom,
  title={Low-complexity transmit beamforming design for massive {MIMO-ISAC} systems},
  author={Liao, Bin and Ngo, Hien Quoc and Matthaiou, Michail and Smith, Peter J},
  booktitle={Proc. IEEE Global Commun. Conf.},
  pages={540--545},
  year={2023},
  organization={IEEE}
}

@inproceedings{Qian_2022_MIMOISAC_IEEE_Globecom,
  title={Joint beamforming design in {DFRC} systems for wideband sensing and {OFDM} communications},
  author={Xiao, Zichao and Liu, Rang and Li, Ming and Liu, Yang and Liu, Qian},
  booktitle={Proc. IEEE Global Commun. Conf.},
  pages={1631--1636},
  year={2022},
  organization={IEEE}
}

@article{Zhi_2023_robust_IEEE_TVT,
  title={Robust beamforming design for dual-function radar-communication system},
  author={Liao, Bin and Xiong, Xue and Quan, Zhi},
  journal={IEEE Trans. Veh. Technol.},
  volume={72},
  number={6},
  pages={7508--7516},
  year={2023},
  publisher={IEEE}
}

@article{Hongbin_2024_lowcomplexity_IEEE_IOT,
  title={Low-complexity joint transceiver optimization for mm{W}ave/{TH}z {MU-MIMO} {ISAC} systems},
  author={Wang, Peilan and Fang, Jun and Zeng, Xianlong and Chen, Zhi and Li, Hongbin},
  journal={IEEE Internet Things J.},
  volume={12},
  number={5},
  pages={5289--5304},
  year={2024},
  publisher={IEEE}
}

@inproceedings{ Ye_2025_lowcomplexity_IEEERad,
  title={Low-complexity {B}eamforming {D}esign for {T}arget {A}o{A} {E}stimation and {MIMO} {C}ommunication},
  author={He, Yichen and Yi, Wei and Cao, Ziyi and Yuan, Ye},
  booktitle={2025 IEEE Radar Conf. (RadarConf25)},
  pages={1338--1343},
  year={2025},
  organization={IEEE}
}

@inproceedings{Xiao_2021_ISAC_TBF_IEEE_Globecom,
  title={Transmit beamforming optimization for integrated sensing and communication},
  author={Hua, Haocheng and Xu, Jie and Han, Tony Xiao},
  booktitle={Proc. IEEE Global Commun. Conf.},
  pages={01--06},
  year={2021},
  organization={IEEE}
}

@book{ben_2001_lectures_complexity,
  title={Lectures on modern convex optimization: analysis, algorithms, and engineering applications},
  author={Ben-Tal, Aharon and Nemirovski, Arkadi},
  year={2001},
  publisher={SIAM}
}

@misc{mosek_2025,
  title={Mosek Fusion {API} for {P}ython 11.0.4. {A}vailable at: http://docs.mosek.com.},
  author={MOSEK, ApS},
  year={2025}
}
 \vspace{12pt}

\end{document}